\documentclass[10pt,letterpaper]{article}
\usepackage{lmodern}
\usepackage[T1]{fontenc}
\DeclareFontShape{T1}{lmr}{m}{n}{<-8.5>ec-lmr8<8.5-9.5>ec-lmr9<9.5-11.5>ec-lmr10<11.5-16>ec-lmr12<16->ec-lmr17}{}
\DeclareFontShape{T1}{lmr}{bx}{n}{<-11.5>ec-lmbx10<11.5->ec-lmbx12}{}
\DeclareFontShape{T1}{lmr}{m}{it}{<->ec-lmri10}{}
\DeclareMathSizes{10}{10}{7}{7}
\DeclareMathSizes{9}{10}{7}{7}
\DeclareMathSizes{8}{10}{7}{7}
\usepackage[margin=0.82in,top=0.77in,bottom=0.79in,footskip=25pt]{geometry}
\usepackage{amsmath,graphicx,booktabs,caption,titlesec}
\usepackage{xcolor,xurl}
\definecolor{ink}{RGB}{20,51,70}
\definecolor{linkblue}{RGB}{12,83,114}
\usepackage[colorlinks=true,linkcolor=linkblue,urlcolor=linkblue,citecolor=linkblue,
  pdftitle={InFORM: InSAR Foundation Model for Observation and Risk Monitoring},
  pdfauthor={Ashutosh Tiwari et al.}]{hyperref}
\titleformat{\section}{\large\bfseries\color{ink}}{\thesection}{.7em}{}
\titleformat{\subsection}{\normalsize\bfseries\color{ink}}{\thesubsection}{.7em}{}
\titlespacing*{\section}{0pt}{11pt plus 2pt minus 2pt}{4pt}
\titlespacing*{\subsection}{0pt}{8pt plus 2pt minus 1pt}{3pt}
\begin{document}

\begingroup
\centering
{\fontsize{18}{21}\selectfont\bfseries\color{black}
 InFORM: InSAR Foundation Model for\\
 Observation and Risk Monitoring\par}
\vspace{7pt}
{\fontsize{10.5}{13.5}\selectfont
Ashutosh Tiwari\textsuperscript{1*}, Manoochehr Shirzaei\textsuperscript{1,2,3*},
Jonathan Lucy\textsuperscript{1}, Carmen Atkins\textsuperscript{1},\\
Mahmoud Reshadati Jobeni\textsuperscript{1}, Oluwaseyi Dasho\textsuperscript{1},
Abhishek Anand\textsuperscript{4}, Leonard Ohenhen\textsuperscript{4}, Susanna Werth\textsuperscript{1}\par}
\vspace{5pt}
{\footnotesize
\textsuperscript{1}Department of Geosciences, Virginia Tech, Blacksburg, VA, USA\\
\textsuperscript{2}United Nations University Institute for Water, Environment and Health (UNU-INWEH), Richmond Hill, ON, Canada\\
\textsuperscript{3}UNESCO Land Subsidence International Initiative (laSII), Place de Fontenoy 7, Paris, France\\
\textsuperscript{4}Department of Earth System Sciences, University of California, Irvine, USA\\[3pt]
\textsuperscript{*}Corresponding authors\quad
\href{mailto:ashutosh22@vt.edu}{ashutosh22@vt.edu}\quad
\href{mailto:shirzaei@vt.edu}{shirzaei@vt.edu}\par}
\endgroup
\vspace{6pt}
{\color{ink}\hrule height 0.6pt}
\vspace{6pt}
{\small
\noindent\textbf{Abstract}\quad Satellite interferometric synthetic aperture radar (InSAR) records ground deformation across cities,
coasts, volcanoes and fault zones, yet its multi-temporal observations remain difficult to exploit
across regions and applications. Most Earth-observation foundation models learn from optical, radar,
hyperspectral and other satellite imagery, sometimes supplemented with climate and environmental data.
Geodetic displacement time series are not typically part of their pretraining data, so these models
capture surface appearance and spatial context rather than the evolution of crustal or structural
motion. Here we introduce InFORM (InSAR Foundation Model for Observation and Risk Monitoring), to our
knowledge the first foundation model pretrained directly on InSAR displacement time series. Using
self-supervised masked reconstruction, InFORM learns from approximately 575 million measurement-pixels
across eight deformation domains. Its Transformer architecture is trained to account for acquisition
timing and missing observations, and produces compact 128-dimensional representations for downstream
applications. In the geographically unseen Cascadia subduction zone, InFORM achieved forecast RMSE of
4.85--4.93~mm without regional fine-tuning, outperforming linear and seasonal models across all horizons
and reducing RMSE relative to persistence by 10.6\% and 17.2\% at 180 and 365 days, respectively. In the
central Andes (Chile), a test region with larger and more abrupt deformation, training a forecasting
head on 5\% of regional measurement points reduced the 90-day forecast error from 18.35 to 16.45~mm.
Zero-shot embeddings further distinguished urban deformation patterns in Los Angeles and Hong Kong; in
Ridgecrest, 69.4\% of the highest-scoring change points were dated within $\pm$30 days of the 2019
earthquake. These results indicate that InFORM provides a transferable basis for deformation analysis,
with forecasting gains governed by local dynamics and horizon-dependent predictability.\par
\vspace{4pt}
\par}

\section{Introduction}\label{sec:1}

By 2040, nearly one in five people may live on land with a high probability of subsidence
(Herrera-García et~al., \hyperlink{bib:HerreraGarcia2021}{2021}). Subsidence lowers coastal cities
toward rising seas (Ohenhen et~al., \hyperlink{bib:Ohenhen2024}{2024}), while landslides, volcanic
eruptions and earthquakes can change the surface within hours. Measuring these changes requires
observations that are repeated, cover large areas and work through clouds and at night. Synthetic
aperture radar (SAR) provides such observations because it illuminates the surface with its own
microwave signal, and SAR imagery has been used to map damage after earthquakes (Watanabe et~al.,
\hyperlink{bib:Watanabe2016}{2016}). Interferometric synthetic aperture radar (InSAR) uses the phase of
the returned signal, comparing repeated acquisitions to measure ground motion at millimeter to
centimeter scale over large areas (Ferretti et~al., \hyperlink{bib:Ferretti2001}{2001}; Berardino et
al., \hyperlink{bib:Berardino2002}{2002}; Hooper et~al., \hyperlink{bib:Hooper2004}{2004}). These
measurements reveal sinking coastal cities (Shirzaei and Bürgmann, \hyperlink{bib:Shirzaei2018}{2018};
Ohenhen et~al., \hyperlink{bib:Ohenhen2024}{2024}), creeping landslides (Strozzi et~al.,
\hyperlink{bib:Strozzi2018}{2018}), moving glaciers (Kumar et~al., \hyperlink{bib:Kumar2011}{2011}),
deforming infrastructure (Bayaraa et~al., \hyperlink{bib:Bayaraa2023}{2023}), inflating volcanoes (Biggs
and Pritchard, \hyperlink{bib:Biggs2017}{2017}) and earthquake ruptures (Fielding et~al.,
\hyperlink{bib:Fielding2020}{2020}). Persistent scatterer and small-baseline methods (and variants) turn
repeated acquisitions into displacement time series for each measurement point (Ferretti et~al.,
\hyperlink{bib:Ferretti2001}{2001}; Berardino et~al., \hyperlink{bib:Berardino2002}{2002}; Hooper et
al., \hyperlink{bib:Hooper2004}{2004}; Hooper, \hyperlink{bib:Hooper2008}{2008}; Crosetto et~al.,
\hyperlink{bib:Crosetto2016}{2016}), and operational services now produce such time series for hundreds
of millions of points across Europe, North and Central America and tectonically active regions elsewhere
(Lazecký et~al., \hyperlink{bib:Lazecky2020}{2020}; NASA JPL, \hyperlink{bib:NASAJPL2025}{2025};
Crosetto et~al., \hyperlink{bib:Crosetto2026}{2026}; ForM@Ter, \hyperlink{bib:ForMTer2026}{2026}). The
archive of InSAR displacement time series is now large enough to learn from.

Learning from this large archive is harder than its size suggests. Each processing chain chooses its own
reference point and epoch, scatterer-selection criteria and corrections for atmospheric delay and
unwrapping errors, and the resulting products also differ in viewing geometry and temporal sampling
(Hanssen, \hyperlink{bib:Hanssen2001}{2001}; Crosetto et~al., \hyperlink{bib:Crosetto2016}{2016}). Each
time series records cumulative motion relative to its first epoch, at irregular intervals, with gaps
where the signal decorrelates and with temporally correlated errors. Deformation behavior ranges from
gradual subsidence and seasonal cycles to abrupt coseismic offsets, and displacement magnitudes differ
widely between regions. Many studies therefore reduce each time series to a single mean velocity,
discarding the temporal behavior that often signals a change in hazard.

Machine learning and deep learning methods offer a way to use the full displacement time series rather
than a single velocity, and the volume of InSAR data now exceeds what analysts can inspect manually.
These methods have entered the InSAR workflow at two stages. During processing, learning-based methods
select reliable measurement pixels (Tiwari et~al., \hyperlink{bib:Tiwari2020}{2020}) and separate small
deformation signals from noise in displacement time series (Rouet-Leduc et~al.,
\hyperlink{bib:RouetLeduc2021}{2021}). At the interpretation stage, deep learning models such as
convolutional neural networks detect volcanic and slow deformation over natural hazard zones
(Anantrasirichai et~al., \hyperlink{bib:Anantrasirichai2018}{2018},
\hyperlink{bib:Anantrasirichai2019}{2019}), and deformation patterns in the built environment
(Anantrasirichai et~al., \hyperlink{bib:Anantrasirichai2020}{2020}). Clustering and dimensionality
reduction methods group measurement points with similar temporal histories and locate hotspots (Chang
and Hanssen, \hyperlink{bib:Chang2016}{2016}; Festa et~al., \hyperlink{bib:Festa2023}{2023}; Tiwari and
Shirzaei, \hyperlink{bib:Tiwari2024}{2024}), and recurrent networks forecast future displacement,
although more complex models do not always outperform simpler ones (Hill et~al.,
\hyperlink{bib:Hill2021}{2021}). Because labeled deformation is scarce, many of these models are trained
on synthetic examples (Anantrasirichai et~al., \hyperlink{bib:Anantrasirichai2019}{2019}; Rouet-Leduc et
al., \hyperlink{bib:RouetLeduc2021}{2021}), and each is built for one task on data from one region or
deformation process. Their performance therefore depends on the displacement magnitudes, noise and
sampling in their training data. Evaluation can also be optimistic. Neighboring InSAR points are
strongly correlated, so random splits into training and test sets measure interpolation rather than
geographic generalization. A few studies have tested transfer between regions (Anantrasirichai et~al.,
\hyperlink{bib:Anantrasirichai2019}{2019}; Rouet-Leduc et~al., \hyperlink{bib:RouetLeduc2021}{2021};
Yang et~al., \hyperlink{bib:Yang2024}{2024}), but no shared representation of displacement histories
exists across deformation environments.

Self-supervised learning addresses both limitations, the shortage of labels and the restriction to one
task or region. Instead of labels or synthetic examples, it learns from the structure of the data
itself, for example by predicting masked observations or by matching different views of the same sample
(Chen et~al., \hyperlink{bib:Chen2020}{2020}; Grill et~al., 2020; Zbontar et~al.,
\hyperlink{bib:Zbontar2021}{2021}; He et~al., \hyperlink{bib:He2022}{2022}). A model pretrained this way
on a large and diverse archive becomes a foundation model, whose learned representation can be adapted
to many downstream tasks with few or no labels. Transformers, which relate observations to one another
through attention (Vaswani et~al., \hyperlink{bib:Vaswani2017}{2017}), are the usual architecture for
such models. The approach has produced representation-learning methods for general time series (Eldele
et~al., \hyperlink{bib:Eldele2021}{2021}; Zerveas et~al., \hyperlink{bib:Zerveas2021}{2021}; Yue et~al.,
\hyperlink{bib:Yue2022}{2022}) and foundation models for optical, multispectral, radar backscatter and
multimodal satellite imagery (Cong et~al., \hyperlink{bib:Cong2022}{2022}; Bastani et~al.,
\hyperlink{bib:Bastani2023}{2023}; Fuller et~al., \hyperlink{bib:Fuller2023}{2023}; Reed et~al.,
\hyperlink{bib:Reed2023}{2023}; Guo et~al., \hyperlink{bib:Guo2024}{2024}; Hong et~al.,
\hyperlink{bib:Hong2024}{2024}; Smith et~al., \hyperlink{bib:Smith2023}{2023}; Szwarcman et~al.,
\hyperlink{bib:Szwarcman2024}{2024}). Embedding products such as AlphaEarth Foundations and TESSERA now
enable users to apply pretrained representations without training their own models (Brown et~al.,
\hyperlink{bib:Brown2025}{2025}; Feng et~al., \hyperlink{bib:Feng2026}{2026}). In geodesy, GNSS-FM has
extended pretraining to daily GNSS records from sparse stations (Teutschmann et~al.,
\hyperlink{bib:Teutschmann2026}{2026}). However, none of these models learns from InSAR displacement
time series, and none is designed for their irregular sampling, gaps and relative referencing.

Here we develop InFORM (InSAR Foundation Model for Observation and Risk Monitoring), to our knowledge
the first foundation model for InSAR displacement time series. InFORM is a self-supervised Transformer
pretrained by masked reconstruction on $\sim$575 million time series from eight deformation domains,
harmonized from products of different processing chains. It encodes acquisition dates and observation
availability and compresses each time series into a 128-dimensional embedding. Tasks that earlier
studies addressed with separate models, such as reconstructing missing observations, forecasting
displacement, grouping similar deformation histories and detecting changes, then become downstream uses
of a single representation. If that representation is general, the model should still recover missing
observations in time series from regions it has not seen. Training a forecasting head on a small
fraction of regional measurement points may improve forecasting accuracy without retraining the
pretrained encoder. And embeddings learned without labels should separate deformation patterns and
localize hazard events over a time series. We pretrain InFORM, evaluate its reconstruction and
forecasting skill within and beyond the pretraining coverage, and test its embeddings in downstream
applications.

\section{Study sites and datasets}\label{sec:2}

\begin{figure}[!htbp]
\centering
\includegraphics[width=1\linewidth]{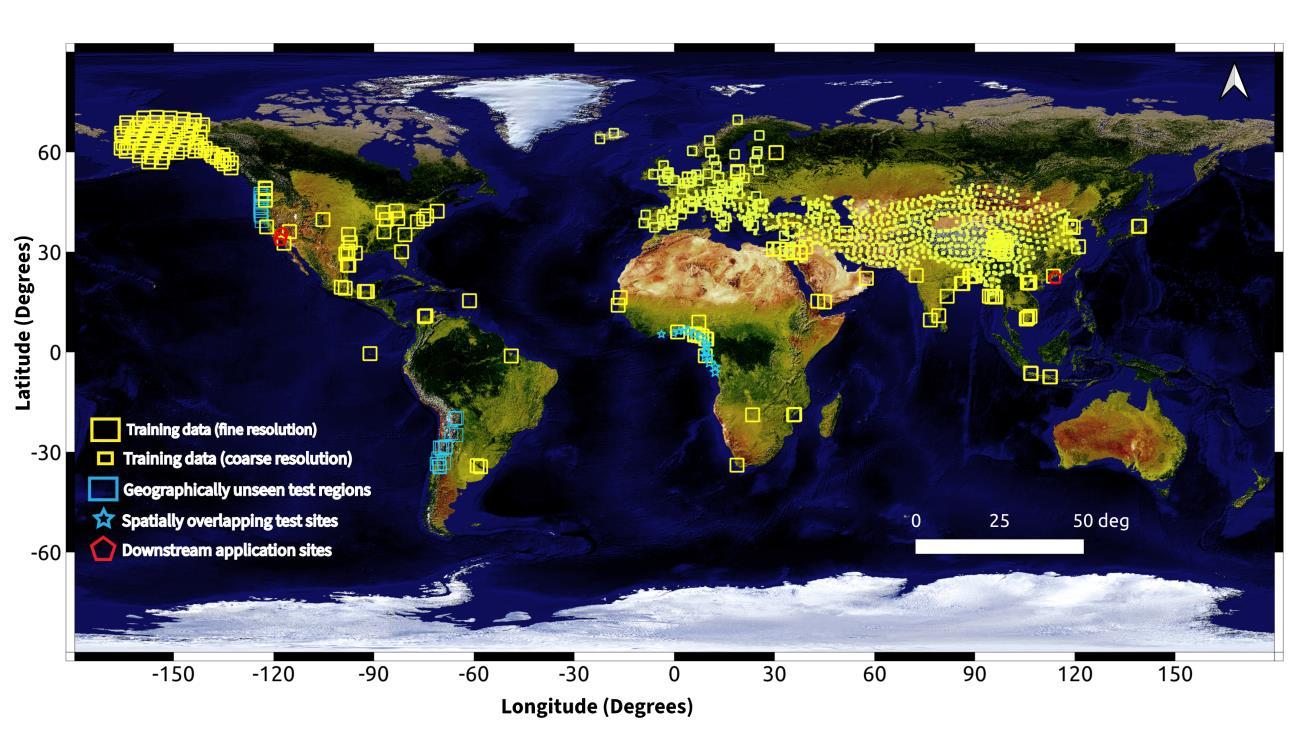}
\caption{Locations of InSAR displacement time series used in this study. Yellow rectangles mark pretraining
datasets, with large symbols for fine-resolution and small symbols for coarse-resolution products. Cyan
rectangles mark test regions excluded from pretraining, and cyan stars mark evaluation sites within the
pretraining coverage. Red pentagons mark downstream-application sites.}\label{fig:1}
\end{figure}

The InFORM pretraining dataset combines InSAR displacement time series corresponding to cities, river
deltas, volcanoes, fault zones, arid basins and high-latitude regions (Fig.~\ref{fig:1}, yellow
rectangles). Displacement products for major cities, river deltas and Alaska were processed with the
Wavelet-based InSAR (WabInSAR) method (Shirzaei and Bürgmann, \hyperlink{bib:Shirzaei2012}{2012};
Shirzaei, \hyperlink{bib:Shirzaei2013}{2013}). Those for the Galápagos volcanoes (Yunjun and Amelung,
\hyperlink{bib:Yunjun2021}{2021}), the Ganzi-Yushu earthquake region and the Arabian Peninsula (Saudi
Arabia, Yemen and Oman) subsidence regions were processed with the Miami InSAR Time-series software in
Python (MintPy; Yunjun et~al., \hyperlink{bib:Yunjun2019}{2019}). The remaining products were obtained
from the COMET LiCSAR archive (Lazecký et~al., \hyperlink{bib:Lazecky2020}{2020}) and the European
Ground Motion Service (EGMS; Crosetto et~al., \hyperlink{bib:Crosetto2020}{2020},
\hyperlink{bib:Crosetto2026}{2026}). These sources differ in spatial resolution, temporal coverage,
viewing geometry and processing method, and Fig.~\ref{fig:1} distinguishes fine-resolution from
coarse-resolution products used in training by symbol size (large and small yellow rectangles,
respectively). All products were converted to a common data structure that stores, for each measurement
point, the LOS displacement, acquisition dates, geographic coordinates and an indicator of observation
availability. Each time series was referenced to its first valid observation, and missing measurements
were flagged separately from observed zero displacement. Acquisition dates were kept in their original
form because temporal sampling differs among products. Mean LOS velocities and quality information were
retained for later use in applications. Following an initial screening requiring at least 50\% valid
displacement observations per time series, 574,936,881 eligible InSAR displacement time series were
retained across the eight deformation domains (Table~\ref{tab:1}). Temporal data-quality requirements
for pretraining windows, including a minimum of 24 acquisitions and 90\% valid observations, are
described in Section~\ref{sec:3.1}.

The archive is grouped into eight deformation domains by dominant process and setting (Fig.~\ref{fig:1};
Table~\ref{tab:1}). Urban and Coastal contain the datasets for the cities, coasts and deltas. Snow
contains high-latitude areas from Alaska and coarser datasets from snow-affected regions available from
the COMET-LiCSAR service. Volcano, Earthquake and Arid subsidence contain the Galápagos, Ganzi-Yushu and
Arabia-Yemen-Oman MintPy products, respectively. The Multi-hazard domain contains COMET-LiCSAR products
from regions affected by several deformation processes, and the Continental mixed domain contains EGMS
products across Europe. These domains differ by more than two orders of magnitude in size, from 0.7
million time series samples (Volcano) to 271 million (Continental mixed), and in mean sampling from 19
to 37 observations per year. The archive was divided into training (70\%), validation (15\%) and test
(15\%) subsets containing 402.3, 87.1 and 85.5 million time series samples. Because neighboring points
share deformation signals, this split tests reconstruction within the pretraining coverage, and
geographic generalization is evaluated separately in regions excluded from pretraining.
Section~\ref{sec:3} describes temporal-window construction and partitioning.

\begin{table}[!htbp]
\centering\small
\caption{Summary of InSAR displacement time-series datasets used for InFORM pretraining. Mean observation
frequency is calculated from the acquisition dates of individual datasets and weighted by the number of
retained InSAR measurement points.}\label{tab:1}
\renewcommand{\arraystretch}{1.1}
\begin{tabular*}{\linewidth}{@{\extracolsep{\fill}}lccrr@{}}
\toprule
\shortstack[l]{Deformation\\domain} & \shortstack{Acquisition\\period} &
\shortstack{SAR\\acquisitions} & \shortstack[r]{Mean\\observations/year} &
\shortstack[r]{InSAR measurement\\points} \\
\midrule
Urban             & 2014--2024 & 80--254  & 18.9 & 33,375,149 \\
Coastal           & 2016--2023 & 79--250  & 28.2 & 79,121,633 \\
Snow              & 2015--2026 & 33--231  & 25.8 & 105,988,457 \\
Volcano           & 2014--2018 & 98       & 27.6 & 734,631 \\
Earthquake        & 2014--2023 & 165--203 & 21.8 & 14,211,521 \\
Arid subsidence   & 2014--2024 & 188--268 & 27.7 & 6,882,920 \\
Multi-hazard      & 2014--2025 & 65--450  & 28.9 & 63,685,063 \\
Continental mixed & 2020--2024 & 64--213  & 37.4 & 270,937,507 \\
\midrule
\textbf{Total} & 2014--2026 & 33--450 & 31.5 & \textbf{574,936,881} \\
\bottomrule
\end{tabular*}
\end{table}

Geographic transfer is evaluated in the Cascadia subduction zone and Chile, both tectonically active and
both excluded from pretraining (Fig.~\ref{fig:1}, cyan rectangles), using Cascadia displacement products
generated using WabInSAR and Chile products from FLATSIM. The coastal region of the Democratic Republic
of the Congo (hereafter coastal DRC), where vertical land motion contributes to relative sea-level rise,
partly overlaps the Coastal pretraining domain (Fig.~\ref{fig:1}, cyan stars) and is used to evaluate
forecasting performance in a low-deformation environment. Another three regions, Los Angeles, Hong Kong
and Ridgecrest, geographically excluded from InFORM pretraining (Fig.~\ref{fig:1}, red pentagons) were
used to test downstream uses of the embeddings (Fig.~\ref{fig:1}, red pentagons). Los Angeles exhibits
deformation from groundwater extraction and recharge, tectonic activity and infrastructure (Riel et~al.,
\hyperlink{bib:Riel2018}{2018}; Tiwari and Shirzaei, \hyperlink{bib:Tiwari2024}{2024}), while Hong Kong
contains settlement of reclaimed land with deformation related to construction (Shi et~al.,
\hyperlink{bib:Shi2023}{2023}). Neither of the cities was included in InFORM pretraining and both are
used to test whether the embeddings separate deformation patterns within an urban area characterized by
several deformation zones. Ridgecrest, California, was used to evaluate whether temporal changes in
frozen InFORM representations could identify deformation associated with the July 2019 earthquake
sequence (Fielding et~al., \hyperlink{bib:Fielding2020}{2020}).

\section{Methodology}\label{sec:3}

InFORM is developed in two stages (Fig.~\ref{fig:2}). First, a Transformer encoder is pretrained without
labels by reconstructing displacement observations that have been deliberately hidden from it
(Sections~\ref{sec:3.1}--\ref{sec:3.3}). Second, the encoder is frozen and its representations are
tested on reconstruction in held-out and unseen regions, on displacement forecasting and on
embedding-based applications (Sections~\ref{sec:3.4}--\ref{sec:3.6}). Because the data archive combines
products with different reference epochs, displacement scales, sampling rates and data gaps, data
preparation removes the differences that carry no physical meaning and preserves, or deliberately
simulates, those the model must learn to handle.

\subsection{Data preparation}\label{sec:3.1}

Each displacement time series was referenced to its first valid observation to obtain re-referenced
displacement $d_i^{*}(t_k)$ shown in Eq.~\eqref{eq:1}, where $d_i(t_k)$ is the original line-of-sight
(LOS) displacement at measurement point $i$ and acquisition time $t_k$, and $t_{0,i}$ is the first valid
acquisition within the selected window. The re-referenced displacement was normalized (Eq.~\eqref{eq:2})
using a global median of $-0.134$ mm and a robust standard deviation of 7.046~mm (1.4826 times the
median absolute deviation), estimated from 16 million observations sampled equally across the eight
training domains. Normalized displacements were clipped to $[-10,10]$ during pretraining. In the
balanced normalization sample, 4.46\% of observations exceeded the clipping bounds, ranging from
negligible fractions in the Coastal and Snow domains to 20.31\% in Arid subsidence. Temporal windows of
4 years were randomly extracted from displacement histories longer than 4 years, while shorter histories
retained their full acquisition period. Selected windows required at least 24 acquisitions and 90\%
valid observations. To represent differences in temporal sampling, 40\% of training windows retained
their original acquisition frequency, 40\% were subsampled to approximately 12 acquisitions per year and
20\% underwent irregular temporal thinning, in which a random 55--85\% of acquisitions were kept. Each
InSAR dataset was partitioned into a $10\times 10$ spatial grid based on its geographic extent, with
non-empty blocks assigned to training, validation and testing in proportions of approximately 70\%, 15\%
and 15\%, respectively. Although this strategy reduces spatial leakage relative to random point-wise
splitting, spatial correlations may persist across adjacent block boundaries.
\begin{equation}\label{eq:1}
d_i^{*}(t_k) = d_i(t_k)-d_i(t_{0,i})
\end{equation}
\begin{equation}\label{eq:2}
\widetilde{d}_i(t_k) = \frac{d_i^{*}(t_k)-\mu_d}{\sigma_d}
\end{equation}

\subsection{InFORM architecture}\label{sec:3.2}

\begin{figure}[p]
\centering
\includegraphics[width=.995\linewidth]{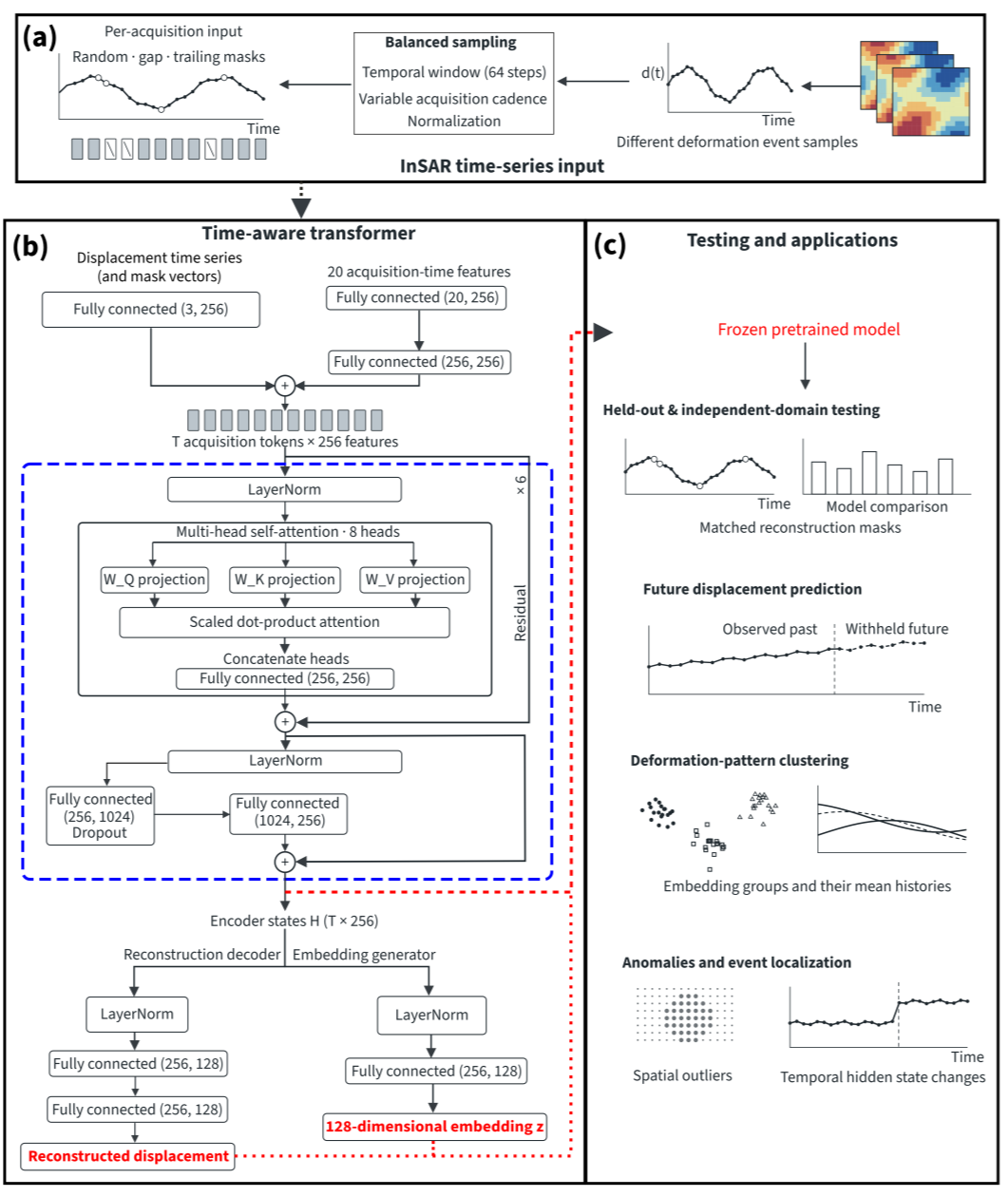}
\caption{InFORM workflow. (a) Displacement histories are sampled in temporal windows with variable acquisition
cadence, balanced across deformation domains, normalized and masked with random, contiguous or trailing
masks. (b) A time-aware Transformer combines the masked displacement, two availability indicators and 20
acquisition-time features and outputs acquisition-specific 256-dimensional states, which a
reconstruction decoder converts to displacement and temporal pooling converts to a 128-dimensional
embedding. (c) The frozen pretrained model is evaluated on held-out and unseen regions and applied to
displacement forecasting, deformation-pattern clustering and event localization.}\label{fig:2}
\end{figure}

InFORM uses a Transformer encoder to learn temporal characteristics of InSAR displacement time series
through self-supervised masked reconstruction (Fig.~\ref{fig:2}b). The architecture contains six encoder
layers with eight attention heads, 256-dimensional hidden states and a 1024-dimensional feed-forward
network, totaling approximately 4.91 million trainable parameters. At acquisition $k$, the model
receives the normalized LOS displacement $\widetilde{d}_{i,k}^{\mathrm{input}}$, the original
observation validity $o_{i,k}$ and the measurement availability $a_{i,k}$ after artificial masking,
which together form the three-channel input shown in Eq.~\eqref{eq:3}:
\begin{equation}\label{eq:3}
x_{i,k} = \begin{bmatrix}
  \widetilde{d}_{i,k}^{\mathrm{input}} \\ o_{i,k} \\ a_{i,k}
\end{bmatrix}
\end{equation}

Missing and artificially withheld displacements are set to zero, and the availability indicators
distinguish them from measured zero displacement. Acquisition time is represented by 20 features
comprising elapsed time, the interval since the previous acquisition, sine and cosine components at
eight periods ranging from 12 days to four years (12, 24, 48, 96, 182.625, 365.25, 730.5 and 1461 days),
and two annual calendar-cycle features. The displacement inputs are projected to the hidden dimension by
a linear layer, and the temporal features by two linear layers with a GELU activation, and the two
projections are summed as shown in Eq.~\eqref{eq:4}, where $W_x$ and $b_x$ are the input projection and
$g_t$ is the learned temporal projection. Multi-head self-attention then relates observations acquired
at different dates through six pre-normalized encoder layers with GELU feed-forward networks and dropout
of 0.1 (Vaswani et~al., \hyperlink{bib:Vaswani2017}{2017}), producing a 256-dimensional state $h_{i,k}$
for each acquisition. These acquisition-specific states are used for displacement reconstruction. For
subsequent applications, the states are averaged over available acquisitions and projected into a
128-dimensional embedding shown in Eq.~\eqref{eq:5}, where $T$ is the number of selected acquisitions
and $g_e$ is a learned projection. A smaller configuration, InFORM-lite, contains four encoder layers,
eight attention heads, 128-dimensional hidden states, a 256-dimensional feed-forward network and
64-dimensional embeddings, totaling approximately 0.58 million parameters. Both configurations follow
identical training procedures, with InFORM-lite and InFORM trained for 15 and 25 epochs, respectively.
\begin{equation}\label{eq:4}
h^{0}_{i,k} = W_x x_{i,k} + b_x + g_t(\tau_k)
\end{equation}
\begin{equation}\label{eq:5}
\bar{h}_i = \frac{\sum_{k=1}^{T} a_{i,k} h_{i,k}}
                {\max\bigl(1,\sum_{k=1}^{T} a_{i,k}\bigr)},
\qquad z_i = g_e(\bar{h}_i) \in \mathrm{R}^{128}
\end{equation}

\subsection{Self-supervised masked reconstruction}\label{sec:3.3}

InFORM was pretrained by reconstructing valid displacement measurements intentionally withheld from the
input histories (Fig.~\ref{fig:2}a). Random masking removed individual acquisitions, contiguous masking
withheld successive acquisitions and trailing masking removed the latest measurements, applied to 50\%,
30\% and 20\% of training samples, respectively. Random masks targeted 30\% of valid observations,
contiguous masks approximately 30\% of acquisition positions and trailing masks the final 15 to 35\% of
valid measurements. The reconstruction decoder estimates normalized LOS displacement from the
acquisition-specific encoder states as shown in Eq.~\eqref{eq:6}, where $g_r$ is the learned
reconstruction function. The loss was computed only over the set $\Omega$ of withheld valid observations
shown in Eq.~\eqref{eq:7}, where $r$ is the normalized displacement residual and $\delta=1$. Parameters
were optimized using AdamW with an initial learning rate of $3\times 10^{-4}$ and weight decay of
$1\times 10^{-5}$ (Kingma and Ba, \hyperlink{bib:Kingma2015}{2015}; Loshchilov and Hutter,
\hyperlink{bib:Loshchilov2019}{2019}), with gradient-norm clipping at 1.0 and the learning rate halved
when the validation loss stopped improving. Training was balanced across the eight deformation domains,
with 300 batches of 2,048 time-series windows sampled per domain per epoch, yielding approximately 4.92
million windows per epoch and 122.9 million nominal exposures over 25 epochs. This strategy prevents
larger domains from dominating optimization, although smaller domains are sampled more frequently
relative to their size. Validation Huber loss was calculated separately for each domain, and the
unweighted mean across domains determined checkpoint selection. InFORM was trained for 25 epochs, with
normalized root-mean-square error (RMSE) also monitored during training and validation.
\begin{equation}\label{eq:6}
\widehat{d}_{i,k} = g_r(h_{i,k})
\end{equation}
\begin{equation}\label{eq:7}
\begin{aligned}
  \mathcal{L}_{\mathrm{Huber}}
    &= \frac{1}{|\Omega|}\sum_{(i,k)\in\Omega}
       \ell_\delta(\widehat{d}_{i,k}-d_{i,k}),\\[3pt]
  \ell_\delta(r)
    &= \begin{cases}
       \tfrac{1}{2}r^2, & |r|\leq\delta,\\
       \delta\bigl(|r|-\tfrac{1}{2}\delta\bigr), & |r|>\delta .
    \end{cases}
\end{aligned}
\end{equation}

\subsection{Reconstruction and geographic generalization}\label{sec:3.4}

After pretraining, the encoder was frozen and evaluated in the four settings shown in Fig.~\ref{fig:2}c.
Reconstruction was evaluated on spatially held-out measurement points within the eight deformation
domains (Fig.~\ref{fig:2}c), using random, contiguous and trailing masks, to examine how errors varied
among deformation environments and acquisition characteristics. For $N$ withheld valid observations,
RMSE and mean absolute error (MAE) were calculated as shown in Eqs.~\eqref{eq:8} and~\eqref{eq:9}, where
$d_j$ and $\widehat{d}_j$ are the observed and reconstructed LOS displacements. Normalized RMSE was used
for comparisons across the eight pretraining domains, while regional errors were reported in physical
displacement units. Geographic transfer was examined using the Cascadia, Chile and coastal West Africa
datasets. Cascadia and Chile were kept strictly geographically unseen, distinguishing geographic
extrapolation from reconstruction on held-out measurement points within the training-data coverage.
\begin{equation}\label{eq:8}
\mathrm{RMSE} = \sqrt{\frac{1}{N}\sum_{j=1}^{N}(\widehat{d}_j-d_j)^2}
\end{equation}
\begin{equation}\label{eq:9}
\mathrm{MAE} = \frac{1}{N}\sum_{j=1}^{N}|\widehat{d}_j-d_j|
\end{equation}

\subsection{Displacement forecasting and regional domain adaptation}\label{sec:3.5}

Forecasting experiments considered horizons of 90, 180 and 365 days within the final four-year window of
each InSAR product. At a forecast cutoff $t_c$, defined by subtracting the forecast horizon from the
final acquisition date, subsequent displacement values were masked while their acquisition-time features
and original observation-status indicators were retained. The frozen pretrained encoder and
reconstruction decoder simultaneously estimated displacements at the masked acquisitions without
autoregressive extrapolation. These forecasts were evaluated separately from those of a
displacement-increment head trained with the encoder frozen (Fig.~\ref{fig:2}c). The increment-based
forecast is expressed relative to the last observed displacement, as shown in Eq.~\eqref{eq:10}, where
$\Delta\widehat{d}_i$ is the displacement increment estimated by the forecasting head from the
acquisition-specific encoder states. Predicted displacements were evaluated without post-hoc vertical
shifting. For Cascadia, forecasts were also compared with persistence, linear trends fitted to the
preceding 365 days or the entire available history, and seasonal regression models containing annual or
annual and semiannual components. All methods were evaluated on identical withheld observations across
the six geographically unseen InSAR products. Regional domain adaptation was tested using the Chile
dataset, with forecasting heads trained on nested subsets containing 5\% and 10\% of the spatial
training measurement points. The 5\% subset was contained within the 10\% subset, and temporal windows
from each measurement point remained in the same partition. The pretrained encoder was not fine-tuned,
and all configurations were compared on the same withheld spatial test histories. Forecasting accuracy
was examined using RMSE, MAE and the Nash--Sutcliffe efficiency (NSE; Nash and Sutcliffe,
\hyperlink{bib:Nash1970}{1970}) shown in Eq.~\eqref{eq:11}, where $\bar{d}$ is the mean observed
displacement over the evaluation period. Results were summarized by forecast horizon and InSAR product
to account for differences in deformation magnitude and temporal characteristics.
\begin{equation}\label{eq:10}
\widehat{d}_i(t_k) = d_i(t_c) + \Delta\widehat{d}_i(t_k\mid t_c),\qquad t_k>t_c
\end{equation}
\begin{equation}\label{eq:11}
\mathrm{NSE} = 1 - \frac{\sum_{j=1}^{N}(d_j-\widehat{d}_j)^2}
                         {\sum_{j=1}^{N}(d_j-\bar{d})^2}
\end{equation}

\subsection{Applications of InFORM embeddings}\label{sec:3.6}

The pretrained representations were evaluated for spatial deformation characterization and
earthquake-related change detection, with the encoder kept frozen. For Los Angeles and Hong Kong,
128-dimensional embeddings were generated separately from four-year windows of the displacement
histories using the frozen encoder. Embeddings were clustered independently for each city using K-means
with Euclidean distance in the native embedding space, without dimensionality reduction. Candidate
cluster numbers were examined using internal clustering diagnostics, and six clusters were retained for
both cities to facilitate interpretation and comparison. Each measurement point was assigned to its
nearest cluster centroid within each window, with the most frequently occurring cluster determining its
final spatial classification. The cluster maps were examined alongside the mean displacement history of
each cluster (Fig.~\ref{fig:2}c). Temporal change scores were calculated from the acquisition-specific
encoder states after subtracting their spatial mean at each acquisition. Two complementary measures were
considered: the Euclidean distance between successive encoder states and the distance between mean
encoder states over five acquisitions before and after each candidate change date. Both measures were
robustly standardized using the temporal median and median absolute deviation, with the larger
standardized value retained at each acquisition. The acquisition corresponding to the maximum score was
identified as the estimated change date for each measurement point. The July 2019 Ridgecrest earthquake
sequence provided an event-oriented evaluation, in which temporal changes in the acquisition-specific
encoder states (Fig.~\ref{fig:2}c) were compared with the displacement time series and the spatial
pattern of coseismic motion, and their timing was examined relative to the earthquake. For Ridgecrest,
change detection was performed retrospectively within a four-year window centered on the 5 July 2019
mainshock, retaining histories with at least 90\% valid observations. The regional standardized anomaly
was calculated as the spatial mean of the robustly standardized local encoder-state shifts at each
acquisition. A corresponding anomaly was calculated directly from InSAR displacement using the absolute
difference between successive observations.

\section{Results}\label{sec:4}

\subsection{Pretraining and reconstruction across deformation domains}\label{sec:4.1}

\begin{figure}[!htbp]
\centering
\includegraphics[width=1\linewidth]{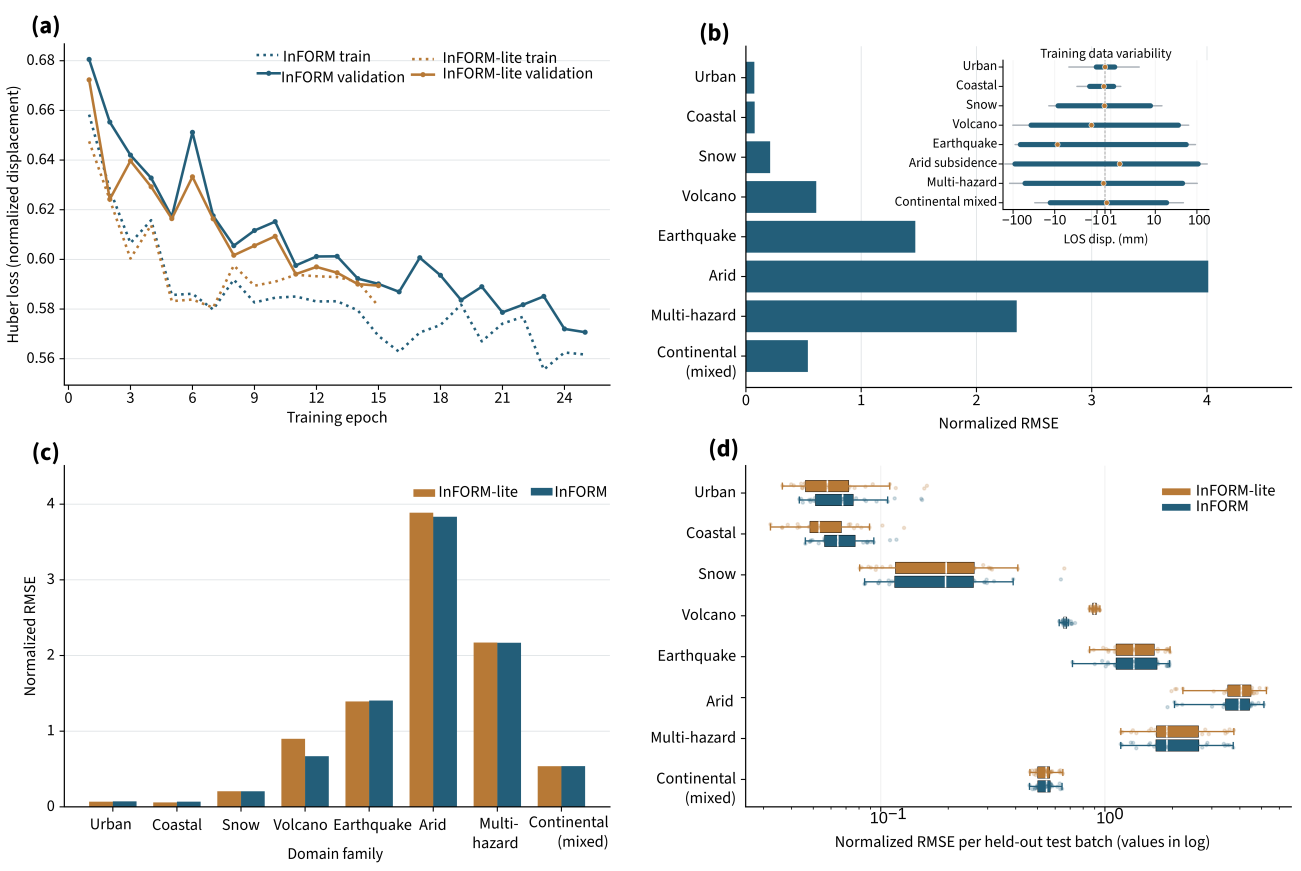}
\caption{Pretraining and reconstruction across deformation domains. (a) Training and balanced validation Huber
loss for InFORM (25 epochs) and InFORM-lite (15 epochs). (b) Validation normalized RMSE of InFORM by
domain at epoch 25. The inset shows the distribution of re-referenced LOS displacement in each domain,
with thin lines spanning the 1st--99th percentiles, thick lines the 5th--95th percentiles and orange
points the medians. (c) Normalized RMSE of InFORM and InFORM-lite for masked reconstruction on spatially
held-out test blocks. (d) Normalized RMSE across 32 held-out test batches per domain, with boxes showing
the interquartile range, central lines the median, whiskers the non-outlier range and points individual
batches. Errors are in normalized displacement units (Eq.~\ref{eq:2}).}\label{fig:3}
\end{figure}

Reconstruction error depended far more on the type of deformation than on model size. Normalized
validation RMSE differed by a factor of about 50 between deformation domains (Fig.~\ref{fig:3}b),
whereas InFORM, with about eight times the parameters of InFORM-lite (4.91 versus 0.58 million), changed
held-out error by 2\% or less in seven of the eight domains (Fig.~\ref{fig:3}c). Fig.~\ref{fig:3}a shows
the training curves for InFORM-lite and InFORM over 15 and 25 epochs, respectively. The validation loss
of InFORM-lite changed little ($<1$\%) between epochs 11 and 15, indicating limited improvement during
the final training epochs. InFORM reached a balanced validation loss of 0.571 at epoch 25
(Fig.~\ref{fig:3}a). Normalized validation RMSE was 0.073 for Urban and 0.076 for Coastal, 0.21 for
Snow, 0.54 for Continental mixed and 0.61 for Volcano, and rose to 1.47 for Earthquake, 2.35 for
Multi-hazard and 3.89 for Arid subsidence. The ordering broadly follows the spread of re-referenced
displacement in each domain (Fig.~\ref{fig:3}b, inset). Urban and Coastal histories span a narrow range,
whereas tectonic, volcanic and multi-process domains combine larger displacements with abrupt changes
and may also differ in measurement quality. With a global robust standard deviation of 7.05~mm
(Eq.~\eqref{eq:2}), these errors correspond to approximately 0.5~mm in the Urban and Coastal domains,
increasing to 10.4, 16.6 and 27.4~mm in the Earthquake, Multi-hazard and Arid subsidence domains,
respectively. The same ordering held on spatially held-out test blocks (Fig.~\ref{fig:3}c). Both models
kept normalized RMSE below 0.1 for Urban and Coastal and near 0.21 for Snow, and Arid subsidence
remained the hardest domain (3.83 for InFORM and 3.89 for InFORM-lite). Volcano was the one domain where
model size mattered, with InFORM reducing RMSE from about 0.90 to 0.67. Errors across the 32 test
batches in each domain were tightly grouped for Urban and Coastal and spread more widely for Earthquake,
Arid subsidence and Multi-hazard (Fig.~\ref{fig:3}d).

\subsection{Forecasting in the unseen Cascadia subduction zone}\label{sec:4.2}

\begin{figure}[!htbp]
\centering
\includegraphics[width=1\linewidth]{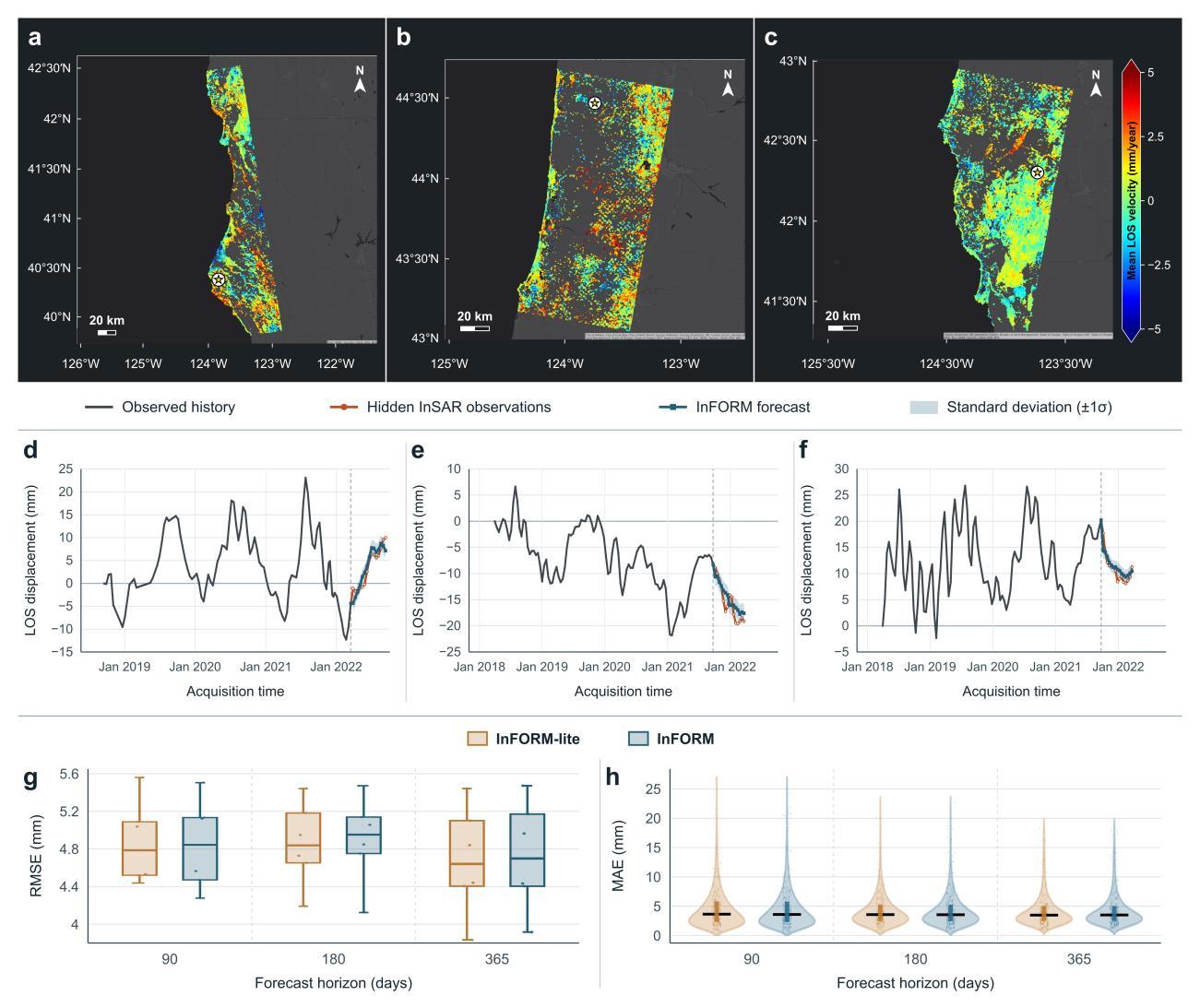}
\caption{Forecasting in the Cascadia subduction zone, which was excluded from pretraining. (a--c) Mean LOS
velocity from three Sentinel-1 products in northern California and Oregon, with stars marking the points
shown in (d--f). (d--f) Observed histories (black), withheld observations (orange) and InFORM forecasts
(blue), with dotted lines at the forecast start and shading showing $\pm$1 standard deviation of the
forecast residuals. (g) RMSE and (h) MAE of InFORM-lite and InFORM at 90, 180 and 365 days across all
test products, without regional fine-tuning. Vertical lines indicate the forecast cutoff.}\label{fig:4}
\end{figure}

The Cascadia subduction zone, used as a test site, covered northern California and Oregon, showing
spatially variable LOS velocity (Fig.~\ref{fig:4}a--c). Six geographically unseen Sentinel-1 datasets,
comprising two ascending and four descending products, were used for quantitative evaluation, of which
three representative products are illustrated in Fig.~\ref{fig:4}a--c. The selected histories combine
trends, short-term fluctuations and changes in rate (Fig.~\ref{fig:4}d--f). Using the pretrained
reconstruction decoder without regional fine-tuning, InFORM followed the main post-cutoff trend in each
example. Forecast cutoffs were defined separately for each product by subtracting the forecast horizon
from its final acquisition date. It reproduced a rise that followed fluctuations of more than 20~mm
(Fig.~\ref{fig:4}d), extended a negative trend while underestimating individual excursions
(Fig.~\ref{fig:4}e), and captured a decline and stabilization after fluctuations of about 25~mm, with
smoother variations than observed (Fig.~\ref{fig:4}f).

Across the six geographically unseen Sentinel-1 products in Cascadia, InFORM achieved mean forecast RMSE
of 4.85, 4.90 and 4.93~mm at 90, 180 and 365 days, respectively. Persistence performed better at the
shortest horizon (4.49~mm), but its error increased to 5.48 and 5.95~mm at 180 and 365 days. InFORM
reduced RMSE relative to persistence by 10.6\% and 17.2\% at these longer horizons, respectively.
Compared with linear extrapolation using the full available displacement history, InFORM reduced RMSE by
11.2\%, 9.3\% and 11.8\% across the three horizons. It also outperformed annual and annual--semiannual
fitting methods in all six test products at each horizon. InFORM-lite gave 4.86, 4.86 and 4.88~mm RMSE
and 3.79, 3.75 and 3.72~mm MAE, and the error distributions of the two models overlapped at every
horizon (Fig.~\ref{fig:4}g,h). Averaged across the three forecast horizons, InFORM and InFORM-lite
achieved lower RMSE than all conventional baselines, including linear trend and harmonic regression
models fitted to the full available history (Table~\ref{tab:2}). Forecast errors remained nearly
constant with increasing forecast horizon for both pretrained models, whereas conventional baselines
generally exhibited larger errors at longer horizons. MAE distributions had long upper tails, reaching
about 25~mm for a small fraction of histories (Fig.~\ref{fig:4}h).

\begin{table}[!htbp]
\centering\small
\caption{Forecasting performance of InFORM and conventional baseline methods across six geographically unseen
Cascadia InSAR products. RMSE values (mm) are averaged equally across products. The final column
represents the mean across the three forecast horizons. Bold values indicate the lowest error in each
column.}\label{tab:2}
\renewcommand{\arraystretch}{1.1}
\begin{tabular*}{\linewidth}{@{\extracolsep{\fill}}lrrrr@{}}
\toprule
Forecasting method & 90 days & 180 days & 365 days & Mean \\
\midrule
Persistence & \textbf{4.49} & 5.48 & 5.95 & 5.31 \\
Linear (365 days) & 6.02 & 6.25 & 6.65 & 6.31 \\
Linear (full history) & 5.46 & 5.40 & 5.58 & 5.48 \\
Annual harmonic & 5.43 & 5.41 & 5.65 & 5.49 \\
Annual and semiannual harmonics & 5.52 & 5.46 & 5.71 & 5.56 \\
\midrule
InFORM-lite & 4.86 & \textbf{4.86} & \textbf{4.88} & \textbf{4.87} \\
InFORM & 4.85 & 4.90 & 4.93 & 4.89 \\
\bottomrule
\end{tabular*}
\end{table}

\subsection{Contrasting deformation on the Congo coast and in the central Andes}\label{sec:4.3}

\begin{figure}[p]
\centering
\includegraphics[width=1\linewidth]{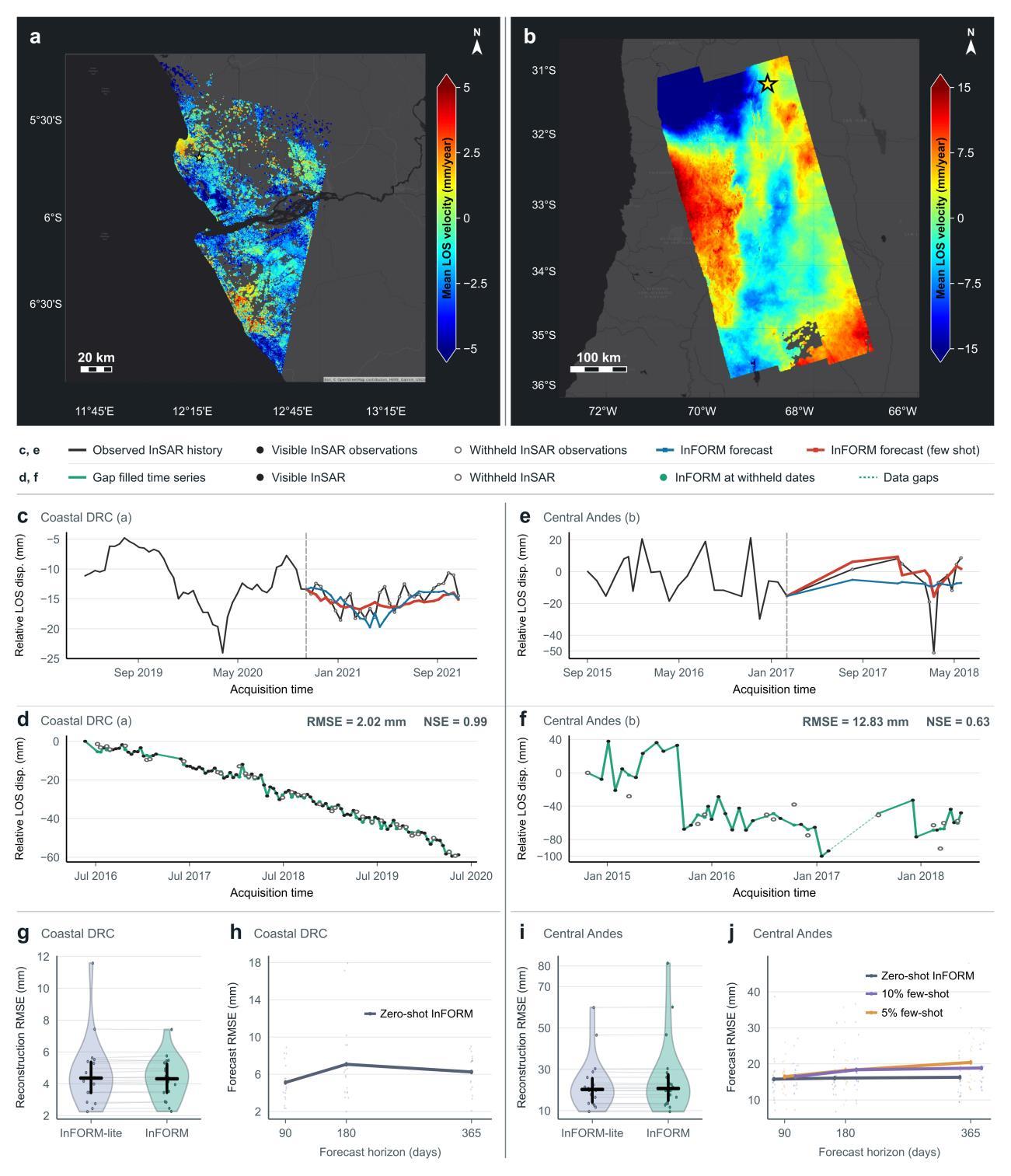}
\caption{Reconstruction and forecasting in coastal DRC and the central Andes. (a,b) Mean LOS velocity for (a) the
Congo estuary coast near Muanda and (b) the central Andes of Chile and western Argentina, with stars
marking the forecast examples. (c,e) Example forecasts from the pretrained model (blue) and a regionally
adapted forecasting head (red), with dashed lines at the forecast start. (d,f) Zero-shot reconstruction
with 30\% of valid observations withheld, showing available observations (black), withheld observations
(open circles) and the completed history (green), with dotted segments marking gaps between
acquisitions. (g,i) Product-level reconstruction RMSE for InFORM-lite and InFORM. (h,j) Forecast RMSE at
90, 180 and 365 days, including heads adapted with 5\% and 10\% of regional training points in Chile.
Panels (g--j) summarize all test products and omit product-level errors above the 98th percentile for
better display. Vertical lines indicate the forecast cutoff.}\label{fig:5}
\end{figure}

Two further regions differ in deformation magnitude (Fig.~\ref{fig:5}a,b). On the Atlantic coast of the
Democratic Republic of the Congo, near Muanda and the Congo River estuary (hereafter coastal DRC), LOS
velocities lie mostly within $\pm$5~mm yr$^{-1}$. In the central Andes of Chile and western Argentina
(hereafter Chile), they reach $\pm$15~mm yr$^{-1}$ or more at some locations. With 30\% of valid
observations withheld, InFORM reconstructed a coastal DRC history exhibiting relatively large cumulative
displacement of about $-60$ mm over four years, achieving an RMSE of 2.02~mm and an NSE of 0.99
(Fig.~\ref{fig:5}d). An Andean example history, with changes of several tens of millimeters between
acquisitions, was reconstructed with an RMSE of 12.83~mm and an NSE of 0.63, with the largest misfits at
abrupt changes and long data gaps (Fig.~\ref{fig:5}f). Across test products, reconstruction RMSE was
concentrated near 4~mm on the coast for both models (Fig.~\ref{fig:5}g). In Chile it was larger, with a
median near 20~mm and a longer upper tail for InFORM than for InFORM-lite (Fig.~\ref{fig:5}i). Forecast
error behaved differently in the two regions (Table~\ref{tab:3}). In coastal DRC, pretrained RMSE rose
from 5.12~mm at 90 days to 7.07 and 8.41~mm at 180 and 365 days (Fig.~\ref{fig:5}h). In Chile,
pretrained RMSE stayed between 18.3 and 19.3~mm at all three horizons. Forecasting heads trained on 5\%
and 10\% of the regional training points lowered RMSE at 90 days (16.45 and 16.44~mm) and 180 days
(18.18 and 18.35~mm). At 365 days, every adapted head was less accurate than the pretrained model (20.41
and 20.39~mm versus 18.32~mm; Fig.~\ref{fig:5}j). The examples show the same pattern
(Fig.~\ref{fig:5}c,e). On the coast, the forecasts reproduce part of the withheld variation. In Chile,
the adapted head extends a positive trend that the observations then reverse in an abrupt negative
excursion, whereas the pretrained forecast changes little.

\begin{table}[!htbp]
\centering\small
\caption{Mean forecast RMSE (mm) for the two test regions with contrasting deformation. Values are averaged over
test products rather than pooled over pixels.}\label{tab:3}
\renewcommand{\arraystretch}{1.1}
\begin{tabular*}{\linewidth}{@{\extracolsep{\fill}}lrrr@{}}
\toprule
Region and model & 90 days & 180 days & 365 days \\
\midrule
Coastal DRC, pretrained & 5.12 & 7.07 & 8.41 \\
Chile, pretrained & 18.35 & 19.27 & 18.32 \\
Chile, adapted head (5\% of training points) & 16.45 & 18.18 & 20.41 \\
Chile, adapted head (10\% of training points) & 16.44 & 18.35 & 20.39 \\
\bottomrule
\end{tabular*}
\end{table}

\subsection{Clustering and change detection}\label{sec:4.4}

\begin{figure}[!htbp]
\centering
\includegraphics[width=1\linewidth]{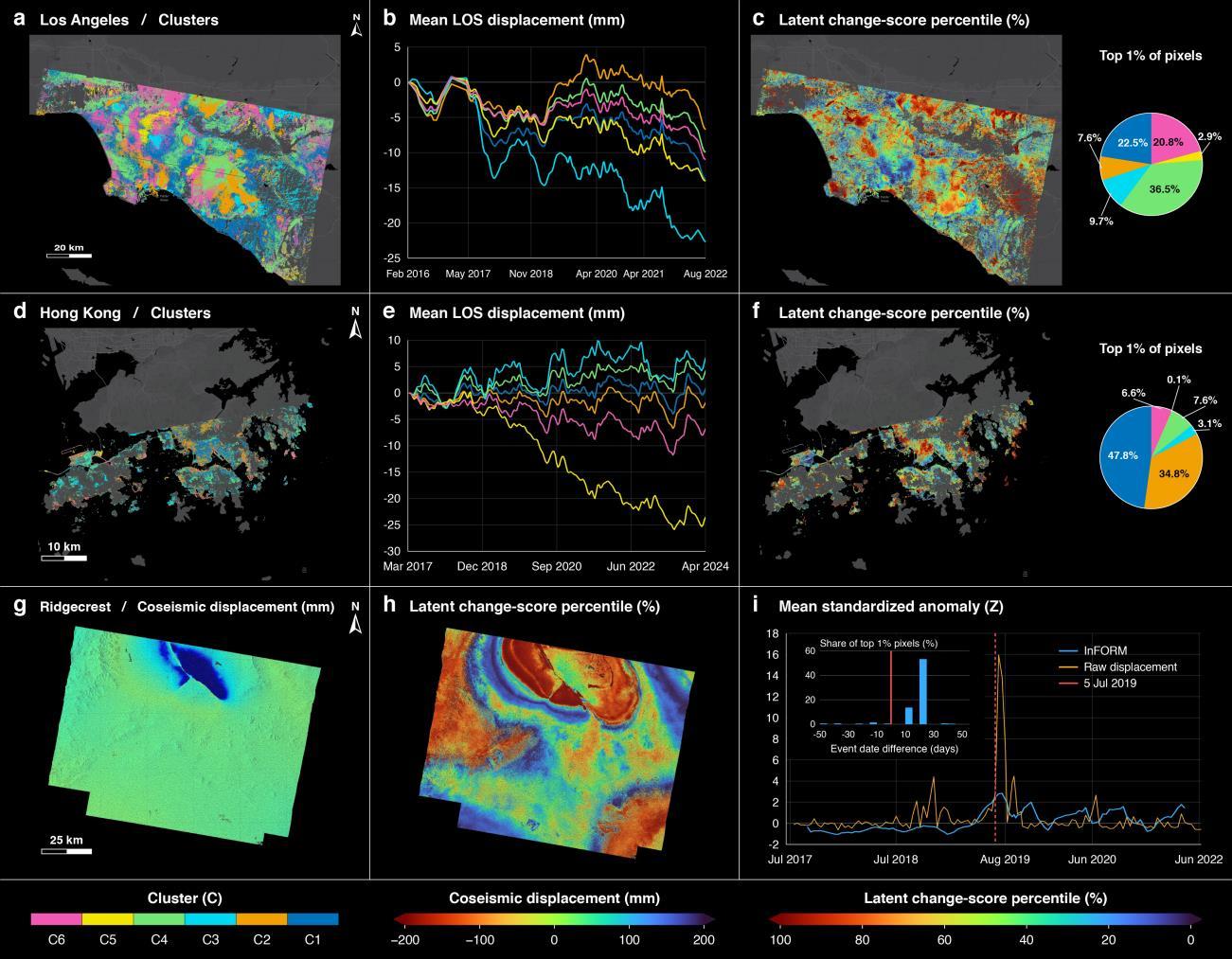}
\caption{Clustering and change detection with frozen InFORM representations. (a--c) Los Angeles and (d--f) Hong
Kong, showing six clusters derived from the embeddings (a,d), cluster-mean LOS displacement histories
(b,e) and change-score percentiles (c,f), with insets giving the cluster composition of the
highest-scoring 1\% of points. Clusters were derived separately for each city, so cluster labels are not
comparable between cities. (g--i) Ridgecrest, showing (g) coseismic LOS displacement of the July 2019
sequence, (h) change-score percentiles and (i) regional standardized anomalies from InFORM states and
from raw displacement, with an inset showing the offset between estimated change dates and 5 July 2019
for the highest-scoring 1\% of points.}\label{fig:6}
\end{figure}

Six clusters derived from the embeddings, without labels or retraining, separated deformation histories
with distinct temporal behavior in Los Angeles and Hong Kong (Fig.~\ref{fig:6}a--f). In Los Angeles, the
clusters differ in cumulative displacement, in rate and in the timing of rate changes. Their mean
histories range from little net motion to about $-22$ mm of LOS displacement between 2016 and 2022
(Fig.~\ref{fig:6}b), and their spatial pattern is consistent with earlier InSAR clustering of the basin
by a task-specific framework (Tiwari and Shirzaei, \hyperlink{bib:Tiwari2024}{2024}). In Hong Kong, mean
histories range from stable groups to about $-23$ mm of LOS displacement between 2017 and 2024
(Fig.~\ref{fig:6}e). Points with high temporal change scores, calculated from the encoder states as
described in Section~\ref{sec:3.6}, were spatially concentrated in both cities, and the highest-scoring
1\% were unevenly distributed among clusters (Fig.~\ref{fig:6}c,f). At Ridgecrest
(Fig.~\ref{fig:6}g--i), 69.4\% of the 106,631 points in the highest-scoring 1\% had estimated change
dates within 30 days of the 5 July 2019 mainshock. The regional anomaly computed from the embeddings
peaks close to the time of the mainshock, though with a weaker signal than the raw InSAR displacement
(Fig.~\ref{fig:6}i).

\section{Discussion}\label{sec:5}

For three decades, InSAR has been analyzed one region, one deformation process and one question at a
time. Each study builds its own detector, classifier or forecaster, and most reduce the displacement
history at each measurement point to a single velocity before interpretation begins. InFORM offers a
different route. Trained without labels to fill gaps in $\sim$575 million displacement histories, a
single encoder learned temporal structure general enough to reconstruct and forecast ground motion in a
subduction zone it had never seen, to group urban deformation by how it evolves and to date an
earthquake without any event labels. The global open-access InSAR archive, rather than any one study,
becomes the source of that knowledge.

The Cascadia experiment carries the weight of this claim. Neighboring InSAR points share deformation and
noise, so points held out within a training region reward interpolation, whereas a region withheld from
pretraining requires the model to carry temporal structure from one setting to another. In Cascadia,
forecast RMSE stayed near 4.9~mm at every horizon from 90 to 365 days without any regional training.
Both InFORM variants also achieved lower mean forecast errors across the three horizons than
conventional persistence, linear trend and harmonic regression models, demonstrating the benefit of
pretrained temporal representations in a geographically unseen region. InSAR displacement thus joins
optical and multispectral imagery as a data type that supports a representation learned once and reused
widely (Szwarcman et~al., \hyperlink{bib:Szwarcman2024}{2024}; Brown et~al.,
\hyperlink{bib:Brown2025}{2025}; Feng et~al., \hyperlink{bib:Feng2026}{2026}), and it extends to dense,
irregularly sampled satellite radar measurements an approach recently shown to benefit daily GNSS
records (Teutschmann et~al., \hyperlink{bib:Teutschmann2026}{2026}). Explicit encoding of acquisition
time is designed to make this pooling possible. The archive spans 19 to 37 observations per year, and a
Transformer given only integer positions would treat two windows with the same number of acquisitions
but different durations as equivalent. Elapsed-time, interval and periodic features remove this
ambiguity, following work on temporal representation learning for irregular and multi-horizon series
(Zerveas et~al., \hyperlink{bib:Zerveas2021}{2021}; Lim et~al., \hyperlink{bib:Lim2021}{2021}; Nie et
al., \hyperlink{bib:Nie2023}{2023}).

Reconstruction accuracy varied more strongly with the deformation domain than with model capacity.
Reconstruction error varied about 50-fold across deformation domains, yet an eightfold increase in model
capacity changed it by about 2\% or less in seven of the eight domains. The domains with the largest
errors, Arid subsidence, Multi-hazard and Earthquake, combine large displacements, abrupt offsets and
heterogeneous processing, and their errors broadly follow the spread of displacement they contain.
Further gains are therefore more likely to come from broadening and harmonizing the archive,
particularly with additional tectonic, volcanic and arid-basin products, than from larger models. The
same result makes the approach practical. InFORM-lite, with 0.58 million parameters, achieved comparable
reconstruction accuracy in most deformation domains, although the larger model performed better in the
Volcano domain. Its smaller architecture offers a practical alternative for generating embeddings across
the hundreds of millions of measurement points distributed by operational InSAR services (Crosetto et
al., \hyperlink{bib:Crosetto2026}{2026}; NASA JPL, \hyperlink{bib:NASAJPL2025}{2025}).

Forecasting showed both the reach and the limits of the learned InFORM representation. In Chile,
forecasting heads trained on 5\% or 10\% of the regional training points reduced 90-day RMSE from 18.35
to about 16.4~mm. This suggests that the frozen encoder supplies much of what regional adaptation needs,
and a small sample of local histories is enough to use it. Because only the forecasting head is trained,
these experiments measure sensitivity to the regional training budget and are better described as
limited-data adaptation than as few-shot fine-tuning. The gain vanished at 365 days, where every adapted
head was less accurate than the pretrained model. Increment heads extend recent regional trends, and
abrupt Andean displacements, such as the negative excursion in Fig.~\ref{fig:5}e, reverse those trends
within the year. This agrees with Hill et al. (\hyperlink{bib:Hill2021}{2021}), who found that more
complex models do not necessarily forecast irregular or weakly periodic InSAR signals better than
simpler ones, which is why we report product-level metrics alongside individual examples rather than
treating selected time series as evidence of general forecast skill.

The embeddings describe how deformation evolves as well as how much has accumulated. In Los Angeles,
clusters differ in the timing of rate changes and in transient behavior as well as in net displacement,
and they recover a spatial organization consistent with a task-specific clustering of the same basin
(Tiwari and Shirzaei, \hyperlink{bib:Tiwari2024}{2024}) without any prior supervised training on Los
Angeles deformation classes. Histories with similar mean velocity may therefore occupy different parts
of the embedding space when they differ in acceleration, seasonality or persistence, information that a
velocity map discards. At Ridgecrest, 69.4\% of the highest-scoring points had estimated change dates
within 30 days of the mainshock, using an encoder that was never explicitly trained for earthquake
detection. The anomaly computed directly from displacement was nevertheless stronger. The value of the
representation lies in reuse rather than in sensitivity. One frozen encoder supports clustering in one
city and event timing in another, whereas a detector built on raw displacement must be designed for each
task. Whether that reuse supports reliable hazard or damage assessment requires event-wise validation
against independent labels.

These results also show how InSAR foundation models should be judged. Benchmarks of geospatial
foundation models have found that strong pretraining does not guarantee gains in every region and task
(Lacoste et~al., \hyperlink{bib:Lacoste2023}{2023}; Szwarcman et~al.,
\hyperlink{bib:Szwarcman2024}{2024}; Marsocci et~al., \hyperlink{bib:Marsocci2024}{2024}; Corley et~al.,
\hyperlink{bib:Corley2026}{2026}), and for InSAR the risk is greater because spatially correlated pixels
make random splits optimistic. We propose four tests as a minimum standard. Geographic holdouts measure
transfer to unseen regions, future-time splits measure forecasting without leakage, corpus holdouts
measure robustness to unseen processing chains, and event-wise validation measures whether learned
changes correspond to real events. InFORM was evaluated under combined geographic and future-time
displacement holdouts in Cascadia and Chile, whereas reconstruction within the pretraining domains was
assessed using spatially held-out measurement points and temporal masking. Generalization to unseen
processing chains and independent event-wise validation remain open challenges.

Several limitations define the next steps. The source archives differ in processing, temporal span,
noise, viewing geometry and displacement scale, and a single global normalization leaves
large-displacement domains with errors several times the robust standard deviation. The encoder is
temporal and does not yet use the spatial neighborhood of each point, although neighboring points share
much of their signal. Although InFORM showed lower mean forecasting errors than conventional
persistence, linear trend and harmonic regression models in Cascadia, broader comparisons with
interpolation methods, recurrent forecasters (Hill et~al., \hyperlink{bib:Hill2021}{2021}) and
general-purpose time-series foundation models remain necessary. The contribution of individual
time-encoding features also remains to be quantified through ablation experiments. Smoothing noisy
source series is a plausible sensitivity test, but it changes the quantity being predicted and must be
evaluated against unsmoothed withheld observations. The path forward keeps the encoder general and moves
causal variables downstream. Pretraining should expand to further deformation environments, and spatial
context and other modalities should be added in controlled experiments that retain the InSAR-only model
as a baseline. Geology, topography, slope, climate, seismicity, buildings, reservoirs and operational
records can then be fused at the application stage, so that each hazard study tests whether one
representation of ground motion serves its purpose. A shared representation of ground motion can turn
three decades of radar archives from maps of average velocity into a record of how the ground moves that
can be searched, compared and forecast.

\section{Conclusions}\label{sec:6}

We asked whether ground motion recorded by InSAR could be learned once and reused, and tested three
predictions that should hold if it could. We proposed InFORM, which encodes the date, interval and
periodic phase of every acquisition together with the displacement and two availability flags, and is
trained by masked reconstruction on $\sim$575 million line-of-sight histories balanced across eight
deformation domains. Applied frozen to the Cascadia subduction zone, which was excluded from
pretraining, InFORM forecasts displacement with RMSE of 4.85--4.93~mm across horizons of 90--365 days,
outperforming conventional forecasting baselines on average. Reconstruction accuracy depends more
strongly on the deformation domain than on model capacity. Error varied about 50-fold between domains,
whereas an eightfold larger model changed it by about 2\% or less in seven of them, so a version with
0.58 million parameters is a practical option for continental-scale inference.

A small regional sample is enough to adapt it. In Chile, a forecasting head trained on 5\% of the
regional points cut 90-day RMSE from 18.35 to 16.45~mm and remained more accurate than the pretrained
model up to 180 days, although no adapted head beat the pretrained model at 365 days. Without
task-specific training, its 128-dimensional embeddings separated urban deformation styles in Los Angeles
and Hong Kong and placed 69.4\% of the strongest Ridgecrest changes within 30 days of the 2019
mainshock, though with a weaker signal than the displacement record. InFORM therefore turns
heterogeneous InSAR archives into a common input for reconstruction, forecasting and characterization.
Further benchmarking, evaluation across unseen processing chains and independent event-wise validation
will establish the wider applicability of these representations to geohazard monitoring and prediction.

\section*{Data and Code Availability}

The InSAR displacement time series used in this study were obtained from publicly available and
independently processed archives, as described in Section~\ref{sec:2}, and remain subject to their
respective data-access conditions. The pretrained InFORM models, source code and documentation are
available at \url{https://github.com/ashutoshgi/InFORM}. A global dataset comprising approximately 575
million 128-dimensional embeddings derived from 1,661 InSAR products, with a compressed archive size of
approximately 99~GB, is available at
\url{https://huggingface.co/datasets/ashutoshgi/inform-global-embeddings_v1}. The source code for InFORM
Explorer, developed to facilitate spatial exploration of the embeddings, is available at
\url{https://github.com/ashutoshgi/InFORM_Explorer}.

\section*{Acknowledgements}

This research was supported by the U.S. Department of Energy, Office of Science, Basic Energy Sciences,
Geosciences Program, under Award No. DE-SC0021956. The authors acknowledge Advanced Research Computing
at Virginia Tech for providing computational resources for model development, training and evaluation.
The authors thank the European Space Agency and the Copernicus programme, the European Ground Motion
Service (EGMS), the Centre for the Observation and Modelling of Earthquakes, Volcanoes and Tectonics
(COMET), NASA's Observational Products for End-Users from Remote Sensing Analysis (OPERA) project, and
the ForM@Ter FLATSIM service for providing SAR observations and InSAR displacement products. The authors
also acknowledge the researchers and institutions responsible for developing and distributing the
regional InSAR datasets used in this study.

\section*{Author contributions}

A.T. and M.S. conceived the study. A.T. designed and implemented the InFORM models, conducted model
training, validation and downstream experiments, generated the global embeddings, and prepared the
original manuscript. M.S. provided the InSAR processing framework and supervised the research. J.L.
contributed to methodological development. J.L., C.A., M.R.J., O.D., A.A., L.O. and S.W. contributed to
data curation and manuscript preparation and revision.

\section*{Competing interests}

The authors declare no competing interests.

\section*{References}

\begingroup
\fontsize{9}{10.45}\selectfont\raggedright
\setlength{\parindent}{0pt}
\setlength{\parskip}{2pt plus 0.5pt}
\newcommand{\entry}[1]{\par\hangindent=1.45em\hangafter=1\noindent\hypertarget{bib:#1}{}}

\entry{Anantrasirichai2018}%
Anantrasirichai, N., Biggs, J., Albino, F., Hill, P., Bull, D.R., 2018. Application of machine learning
to classification of volcanic deformation in routinely generated InSAR data. Journal of Geophysical
Research: Solid Earth 123, 6592--6606. \url{https://doi.org/10.1029/2018JB015911}.

\entry{Anantrasirichai2019}%
Anantrasirichai, N., Biggs, J., Albino, F., Bull, D.R., 2019. The application of convolutional neural
networks to detect slow, sustained deformation in InSAR time series. Geophysical Research Letters 46,
11850--11858. \url{https://doi.org/10.1029/2019GL084993}.

\entry{Anantrasirichai2020}%
Anantrasirichai, N., Biggs, J., Kelevitz, K., et al., 2020. Detecting ground deformation in the built
environment using sparse satellite InSAR data with a convolutional neural network. IEEE Transactions on
Geoscience and Remote Sensing.

\entry{Bastani2023}%
Bastani, F., et al., 2023. SatlasPretrain: A large-scale dataset for remote sensing image understanding.
Proceedings of the IEEE/CVF International Conference on Computer Vision (ICCV).

\entry{Bayaraa2023}%
Bayaraa, M., Rossi, C., Kalaitzis, F., Sheil, B., 2023. Entity embeddings in remote sensing: Application
to deformation monitoring for infrastructure. Remote Sensing 15, 4910.
\url{https://doi.org/10.3390/rs15204910}.

\entry{Berardino2002}%
Berardino, P., Fornaro, G., Lanari, R., Sansosti, E., 2002. A new algorithm for surface deformation
monitoring based on small baseline differential SAR interferograms. IEEE Transactions on Geoscience and
Remote Sensing 40, 2375--2383.

\entry{Brown2025}%
Brown, C.F., Kazmierski, M.R., Pasquarella, V.J., et al., 2025. AlphaEarth Foundations: An embedding
field model for accurate and efficient global mapping from sparse label data. arXiv, arXiv:2507.22291.
\url{https://doi.org/10.48550/arXiv.2507.22291}.

\entry{Biggs2017}%
Biggs, J., Pritchard, M.E., 2017. Global volcano monitoring: What does it mean when volcanoes deform?
Elements 13, 17--22.

\entry{Chang2016}%
Chang, L., Hanssen, R.F., 2016. A probabilistic approach for InSAR time-series postprocessing. IEEE
Transactions on Geoscience and Remote Sensing 54, 421--430.
\url{https://doi.org/10.1109/TGRS.2015.2459037}.

\entry{Chen2020}%
Chen, T., Kornblith, S., Norouzi, M., Hinton, G., 2020. A simple framework for contrastive learning of
visual representations. Proceedings of the 37th International Conference on Machine Learning (ICML).

\entry{Cong2022}%
Cong, Y., et al., 2022. SatMAE: Pre-training transformers for temporal and multi-spectral satellite
imagery. Advances in Neural Information Processing Systems 35.

\entry{Corley2026}%
Corley, I., Lehmann, N., Robinson, C., Tseng, G., Fuller, A., et al., 2026. No one knows the state of
the art in geospatial foundation models. arXiv, arXiv:2605.12678. \url{https://arxiv.org/abs/2605.12678}

\entry{Crosetto2016}%
Crosetto, M., Monserrat, O., Cuevas-González, M., Devanthéry, N., Crippa, B., 2016. Persistent scatterer
interferometry: A review. ISPRS Journal of Photogrammetry and Remote Sensing 115, 78--89.

\entry{Crosetto2020}%
Crosetto, M., Solari, L., Mróz, M., et al., 2020. The evolution of wide-area DInSAR: From regional and
national services to the European Ground Motion Service. Remote Sensing 12.

\entry{Crosetto2026}%
Crosetto, M., Cuevas-González, M., Moldestad, D.A., et al., 2026. European Ground Motion Service: A
decade of Sentinel-1 observations. Remote Sensing of Environment.
\url{https://doi.org/10.1016/j.rse.2026.115389}.

\entry{Eldele2021}%
Eldele, E., Ragab, M., Chen, Z., et al., 2021. Time-series representation learning via temporal and
contextual contrasting. Proceedings of the International Joint Conference on Artificial Intelligence
(IJCAI).

\entry{Feng2026}%
Feng, Z., et al., 2026. TESSERA: Temporal embeddings of surface spectra for Earth representation and
analysis. Proceedings of the IEEE/CVF Conference on Computer Vision and Pattern Recognition (CVPR).

\entry{Ferretti2001}%
Ferretti, A., Prati, C., Rocca, F., 2001. Permanent scatterers in SAR interferometry. IEEE Transactions
on Geoscience and Remote Sensing 39, 8--20.

\entry{Festa2023}%
Festa, D., Novellino, A., Hussain, E., Bateson, L., Casagli, N., Confuorto, P., Del Soldato, M.,
Raspini, F., 2023. Unsupervised detection of InSAR time series patterns based on PCA and K-means
clustering. International Journal of Applied Earth Observation and Geoinformation 118, 103276.
\url{https://doi.org/10.1016/j.jag.2023.103276}.

\entry{Fielding2020}%
Fielding, E.J., Liu, Z., Stephenson, O.L., Zhong, M., Liang, C., Moore, A.W., Yun, S., Simons, M., 2020.
Surface deformation related to the 2019 Mw 7.1 and 6.4 Ridgecrest earthquakes in California from GPS,
SAR interferometry, and SAR pixel offsets. Seismological Research Letters 91, 2035--2046.
\url{https://doi.org/10.1785/0220190302}.

\entry{ForMTer2026}%
ForM@Ter, 2026. FLATSIM: Large-scale multi-temporal Sentinel-1 interferometry service. French Solid
Earth data and services center. \url{https://flatsim.poleterresolide.fr/}.

\entry{Fuller2023}%
Fuller, A., Millard, K., Green, J.R., 2023. CROMA: Remote sensing representations with contrastive
radar-optical masked autoencoders. Advances in Neural Information Processing Systems 36.


\entry{Guo2024}%
Guo, X., Lao, J., Dang, B., et al., 2024. SkySense: A multi-modal remote sensing foundation model
towards universal interpretation for Earth observation imagery. Proceedings of the IEEE/CVF Conference
on Computer Vision and Pattern Recognition (CVPR), 27672--27683.

\entry{Hanssen2001}%
Hanssen, R.F., 2001. Radar Interferometry: Data Interpretation and Error Analysis. Kluwer Academic
Publishers.

\entry{He2022}%
He, K., Chen, X., Xie, S., Li, Y., Dollár, P., Girshick, R., 2022. Masked autoencoders are scalable
vision learners. Proceedings of the IEEE/CVF Conference on Computer Vision and Pattern Recognition
(CVPR).

\entry{HerreraGarcia2021}%
Herrera-García, G., Ezquerro, P., Tomás, R., et al., 2021. Mapping the global threat of land subsidence.
Science 371, 34--36. \url{https://doi.org/10.1126/science.abb8549}.

\entry{Hill2021}%
Hill, P., Biggs, J., Ponce-López, V., Bull, D., 2021. Time-series prediction approaches to forecasting
deformation in Sentinel-1 InSAR data. Journal of Geophysical Research: Solid Earth.
\url{https://doi.org/10.1029/2020JB020176}.

\entry{Hong2024}%
Hong, D., Zhang, B., Li, X., et al., 2024. SpectralGPT: Spectral remote sensing foundation model. IEEE
Transactions on Pattern Analysis and Machine Intelligence 46, 5227--5244.
\url{https://doi.org/10.1109/TPAMI.2024.3362475}.

\entry{Hooper2004}%
Hooper, A., Zebker, H., Segall, P., Kampes, B., 2004. A new method for measuring deformation on
volcanoes and other natural terrains using InSAR persistent scatterers. Geophysical Research Letters 31.

\entry{Hooper2008}%
Hooper, A., 2008. A multi-temporal InSAR method incorporating both persistent scatterer and small
baseline approaches. Geophysical Research Letters 35.

\entry{Kingma2015}%
Kingma, D.P., Ba, J., 2015. Adam: A method for stochastic optimization. International Conference on
Learning Representations (ICLR).

\entry{Kumar2011}%
Kumar, V., Venkataramana, G., Høgda, K.A., 2011. Glacier surface velocity estimation using SAR
interferometry technique applying ascending and descending passes in Himalayas. International Journal of
Applied Earth Observation and Geoinformation 13, 545--551.
\url{https://doi.org/10.1016/j.jag.2011.02.004}.

\entry{Lacoste2023}%
Lacoste, A., et al., 2023. GEO-Bench: Toward foundation models for Earth monitoring. Advances in Neural
Information Processing Systems, Datasets and Benchmarks Track.

\entry{Lazecky2020}%
Lazecký, M., Spaans, K., González, P.J., et al., 2020. LiCSAR: An automatic InSAR tool for measuring and
monitoring tectonic and volcanic activity. Remote Sensing 12, 2430.
\url{https://doi.org/10.3390/rs12152430}

\entry{Lim2021}%
Lim, B., Ar{\i}k, S.Ö., Loeff, N., Pfister, T., 2021. Temporal fusion transformers for interpretable
multi-horizon time series forecasting. International Journal of Forecasting 37, 1748--1764.

\entry{Loshchilov2019}%
Loshchilov, I., Hutter, F., 2019. Decoupled weight decay regularization. International Conference on
Learning Representations (ICLR).

\entry{Marsocci2024}%
Marsocci, V., Jia, Y., Le Bellier, G., Kerekes, D., Zeng, L., et al., 2024. PANGAEA: A global and
inclusive benchmark for geospatial foundation models. arXiv, arXiv:2412.04204.
\url{https://arxiv.org/abs/2412.04204}.

\entry{NASAJPL2025}%
NASA Jet Propulsion Laboratory, 2025. OPERA DISP-S1 Product Specification Document, Version 1.0.0. JPL
D-108772.

\entry{Nash1970}%
Nash, J.E., Sutcliffe, J.V., 1970. River flow forecasting through conceptual models part I: A discussion
of principles. Journal of Hydrology 10, 282--290. \url{https://doi.org/10.1016/0022-1694(70)90255-6}.

\entry{Nie2023}%
Nie, Y., Nguyen, N.H., Sinthong, P., Kalagnanam, J., 2023. A time series is worth 64 words: Long-term
forecasting with transformers. International Conference on Learning Representations (ICLR).

\entry{Ohenhen2024}%
Ohenhen, L.O., Shirzaei, M., Ojha, C., Sherpa, S.F., Nicholls, R.J., 2024. Disappearing cities on US
coasts. Nature 627, 108--115. \url{https://doi.org/10.1038/s41586-024-07038-3}.

\entry{Reed2023}%
Reed, C.J., et al., 2023. Scale-MAE: A scale-aware masked autoencoder for multiscale geospatial
representation learning. Proceedings of the IEEE/CVF International Conference on Computer Vision (ICCV).

\entry{Riel2018}%
Riel, B., Simons, M., Ponti, D., Agram, P., Jolivet, R., 2018. Quantifying ground deformation in the Los
Angeles and Santa Ana coastal basins due to groundwater withdrawal. Water Resources Research 54,
3557--3582. \url{https://doi.org/10.1029/2017WR021978}.

\entry{RouetLeduc2021}%
Rouet-Leduc, B., Jolivet, R., Dalaison, M., Johnson, P.A., Hulbert, C., 2021. Autonomous extraction of
millimeter-scale deformation in InSAR time series using deep learning. Nature Communications 12, 6480.
\url{https://doi.org/10.1038/s41467-021-26254-3}.

\entry{Shi2023}%
Shi, X., Zhong, J., Yin, Y., Chen, Y., Zhou, H., Wang, M., Dai, K., 2023. Integrating SBAS-InSAR and
LSTM for subsidence monitoring and prediction at Hong Kong international airport. Ore and Energy
Resource Geology 15, 100032. \url{https://doi.org/10.1016/j.oreoa.2023.100032}.

\entry{Shirzaei2012}%
Shirzaei, M., Bürgmann, R., 2012. Topography correlated atmospheric delay correction in radar
interferometry using wavelet transforms. Geophysical Research Letters 39, L01305.
\url{https://doi.org/10.1029/2011GL049971}.

\entry{Shirzaei2013}%
Shirzaei, M., 2013. A wavelet-based multitemporal DInSAR algorithm for monitoring ground surface motion.
IEEE Geoscience and Remote Sensing Letters 10, 456--460.
\url{https://doi.org/10.1109/LGRS.2012.2208935}.

\entry{Shirzaei2018}%
Shirzaei, M., Bürgmann, R., 2018. Global climate change and local land subsidence exacerbate inundation
risk to the San Francisco Bay Area. Science Advances 4, eaap9234.
\url{https://doi.org/10.1126/sciadv.aap9234}.

\entry{Smith2023}%
Smith, M.J., Fleming, L., Geach, J.E., 2023. EarthPT: A time series foundation model for Earth
observation. arXiv, arXiv:2309.07207. \url{https://arxiv.org/abs/2309.07207}.

\entry{Strozzi2018}%
Strozzi, T., Klime\v{s}, J., Frey, H., Caduff, R., Huggel, C., Wegmüller, U., Cochachin Rapre, A., 2018.
Satellite SAR interferometry for the improved assessment of the state of activity of landslides: A case
study from the Cordilleras of Peru. Remote Sensing of Environment 217, 111--125.
\url{https://doi.org/10.1016/j.rse.2018.08.014}.

\entry{Szwarcman2024}%
Szwarcman, D., et al., 2024. Prithvi-EO-2.0: A versatile multi-temporal foundation model for Earth
observation applications. arXiv, arXiv:2412.02732.

\entry{Teutschmann2026}%
Teutschmann, N., Crocetti, L., Lehmann, F., Trentini, L., Soja, B., 2026. GNSS-DispFM: A self-supervised
foundation model for daily GNSS displacement time series. IEEE Journal of Selected Topics in Applied
Earth Observations and Remote Sensing 19, 33920--33935.
\url{https://doi.org/10.1109/JSTARS.2026.3740122}.

\entry{Tiwari2020}%
Tiwari, A., Narayan, A.B., Dikshit, O., 2020. Deep learning networks for selection of measurement pixels
in multi-temporal SAR interferometric processing. ISPRS Journal of Photogrammetry and Remote Sensing
166, 169--182. \url{https://doi.org/10.1016/j.isprsjprs.2020.06.005}.

\entry{Tiwari2024}%
Tiwari, A., Shirzaei, M., 2024. A novel machine learning and deep learning semi-supervised approach for
automatic detection of InSAR-based deformation hotspots. International Journal of Applied Earth
Observation and Geoinformation 126, 103611. \url{https://doi.org/10.1016/j.jag.2023.103611}.

\entry{Vaswani2017}%
Vaswani, A., et al., 2017. Attention is all you need. Advances in Neural Information Processing Systems
30.

\entry{Watanabe2016}%
Watanabe, M., Thapa, R.B., Ohsumi, T., Fujiwara, H., Yonezawa, C., Tomii, N., Suzuki, S., 2016.
Detection of damaged urban areas using interferometric SAR coherence change with PALSAR-2. Earth,
Planets and Space 68, 131. \url{https://doi.org/10.1186/s40623-016-0513-2}.

\entry{Yang2024}%
Yang, M., Li, S., Yu, H., Wu, H., Li, M., 2024. Revealing urban deformation patterns through InSAR time
series analysis with TCN and transfer learning. The International Archives of the Photogrammetry, Remote
Sensing and Spatial Information Sciences XLVIII-1-2024, 813--820.
\url{https://doi.org/10.5194/isprs-archives-XLVIII-1-2024-813-2024}.

\entry{Yue2022}%
Yue, Z., Wang, Y., Duan, J., Yang, T., Huang, C., Tong, Y., Xu, B., 2022. TS2Vec: Towards universal
representation of time series. Proceedings of the AAAI Conference on Artificial Intelligence.

\entry{Yunjun2019}%
Yunjun, Z., Fattahi, H., Amelung, F., 2019. Small baseline InSAR time series analysis: Unwrapping error
correction and noise reduction. Computers \& Geosciences 133, 104331.
\url{https://doi.org/10.1016/j.cageo.2019.104331}.

\entry{Yunjun2021}%
Yunjun, Z., Amelung, F., 2021. InSAR time-series for Galápagos volcanoes, Ecuador from ALOS and
Sentinel-1. Zenodo. \url{https://doi.org/10.5281/zenodo.4743058}.

\entry{Zbontar2021}%
Zbontar, J., Jing, L., Misra, I., LeCun, Y., Deny, S., 2021. Barlow Twins: Self-supervised learning via
redundancy reduction. Proceedings of the International Conference on Machine Learning (ICML).

\entry{Zerveas2021}%
Zerveas, G., Jayaraman, S., Patel, D., Bhamidipaty, A., Eickhoff, C., 2021. A Transformer-based
framework for multivariate time series representation learning. Proceedings of the ACM SIGKDD
International Conference on Knowledge Discovery and Data Mining.
\par\endgroup

\end{document}